\documentclass[5p,times]{elsarticle}

\usepackage{amsmath,amssymb,amsthm}
\usepackage{graphicx}
\usepackage{booktabs,multirow,array,longtable}
\usepackage{float,listings}

  \usepackage{adjustbox}
  \newenvironment{resulttable}[1][htbp]{\begin{table}[#1]}{\end{table}}
  \newenvironment{resulttabular}[1]
    {\setlength{\tabcolsep}{3pt}\begin{adjustbox}{max width=\columnwidth}\begin{tabular}{#1}}
    {\end{tabular}\end{adjustbox}}

\floatstyle{ruled}
\newfloat{algorithm}{tbp}{loa}
\floatname{algorithm}{Algorithm}
\usepackage{microtype}
\usepackage{xcolor}
\usepackage[colorlinks=true,linkcolor=blue!45!black,citecolor=blue!45!black,urlcolor=blue!45!black]{hyperref}
\usepackage{enumitem}
\usepackage{placeins}
\setlist{nosep}
\newtheorem{proposition}{Proposition}
\newtheorem{theorem}{Theorem}

\newcommand{\ManuscriptTitle}{The Dynamic DRF Family: Rollback, Catch-up, and Precomputed Allocation}
\hypersetup{pdftitle={\ManuscriptTitle},
            pdfauthor={Serdar Metin},pdfsubject={Working research manuscript}}
\newcommand{\ManuscriptAuthor}{Serdar Metin}
\newcommand{\ManuscriptAbstract}{%
Dominant Resource Fairness (DRF) is a fair allocation scheme that generalises max–min fairness to systems with multiple resource types by comparing users’ allocated dominant shares. A task’s dominant share is the largest ratio of its demand for any resource to the system’s total capacity for that resource. In the present study, we develop three variants of DRF for systems in which users arrive and depart. Rollback DDRF (RDDRF) and Catch-up DDRF (CDDRF) use two heaps for bidirectional iteration, assigning tasks through the forward heap and reclaiming them through the backward heap. RDDRF ranks potential donors by the share they would hold immediately before receiving their last task and reclaims tasks in reverse assignment order. Once rebalancing settles, it reproduces the allocation of fresh static DRF. CDDRF uses the minimum allocated dominant share as a reclamation target and passes an outstanding target to subsequent arrivals when its holder is the least-served user. Precomputed DDRF (PDDRF) computes target task counts directly, admits newcomers from residual capacity, and applies net changes on recomputation. Across 180 matched workloads, mean scheduler time increased with capacity for both heap-based variants and stayed comparatively stable for PDDRF at each fixed reserve setting. CDDRF had lower mean scheduler time than zero-reserve PDDRF at base capacity, while zero-reserve PDDRF had lower mean scheduler time than both heap-based variants at twice and four times base capacity. At four times base capacity, widening demand spread increased task stops for all four main configurations, with the smallest proportional increase under CDDRF. PDDRF with a 2\% reserve used less scheduler time and incurred fewer task stops than either heap-based variant at every tested capacity, at the cost of lower resource occupancy. RDDRF offers exact agreement with static DRF after rebalancing, while CDDRF approximates that allocation with lower scheduling cost and fewer task stops.
}

\begin{document}
  \begin{frontmatter}
  \title{\ManuscriptTitle}
  \author{\ManuscriptAuthor}
  \begin{abstract}
  \ManuscriptAbstract
  \end{abstract}
  \end{frontmatter}

\section{Introduction}

Shared computing systems allocate several resources, such as CPU and memory, to users whose tasks demand them in different proportions. An equal number of tasks can give users very different fractions of the system's capacity. A fair allocation therefore needs a way to compare users' allocations across resource types while respecting the capacity of each resource.

Dominant Resource Fairness (DRF) addresses this problem by extending max--min fairness to multiple resources. It compares users by their allocated dominant shares, each of which is the largest fraction of any resource consumed by that user's allocation \cite{ghodsi2011drf}. In the original setting, the users and their fixed per-task resource demands are given. The algorithm uses a minimum heap to select the user with the smallest allocated dominant share, assigns that user one task, and reinserts the user with the updated share. It repeats this process until the next task cannot fit.

To the best of our knowledge, DRF has yet to be generalised to a setting with unrestricted arrivals and departures. We adapt DRF to this setting. The scheduler has no prior knowledge of future users, their number, or their demand vectors. As in the original setting, each user can use any number of tasks. Users continuously consume their current allocations and release all allocated resources upon departure.

When a user arrives, the scheduler must decide which incumbent users to reclaim capacity from to serve the newcomer. Leaving those tasks in place can favour earlier arrivals, while stopping them interrupts service. The choice also affects how much work the scheduler does as the resource pool grows. Our aim is to preserve fair allocations while limiting task stops and scheduling overhead.

We first developed Precomputed DDRF (PDDRF) by extending Precomputed DRF (PDRF) to this setting. PDRF approximates the static DRF allocation within established bounds by computing task counts directly, bypassing the assignment loop \cite{metin2025precomputed}. In developing a benchmark for PDDRF, we arrived at two further algorithms that extend the original DRF assignment mechanism to the dynamic setting.

A property of the original DRF allocation motivated these two algorithms. A user's allocated dominant share can exceed the smallest allocated dominant share by at most one of that user's own task shares \cite{metin2025precomputed}. This bound suggests reclaiming capacity one task at a time. Undoing the latest assignment in the forward DRF order leaves the preceding assignments intact. We add a maximum heap to the original minimum heap to identify candidates for reclamation. The two heaps let the scheduler adjust allocations in either direction.

The resulting heap-based schedulers serve different roles. We see Rollback DDRF (RDDRF) as a natural extension of the original DRF algorithm. It retains the original assignment order and uses that same order in reverse to reclaim tasks. RDDRF provides the benchmark. If the active set remains fixed during rebalancing, its settled allocation matches fresh static DRF on that set. Catch-up DDRF (CDDRF) uses a heuristic to approximate this allocation. While RDDRF is exact, CDDRF offers certain important performance advantages over it.

The three schedulers differ in how they reclaim capacity and admit newcomers.

\begin{itemize}
\item \emph{Rollback DDRF} reclaims tasks in reverse DRF assignment order by ranking donors by the dominant share they would hold before claiming their last task.
\item \emph{Catch-up DDRF} uses the least-served user's share as a catch-up target, inheriting the outstanding target if that user is still catching up.
\item \emph{Precomputed DDRF} admits newcomers from residual capacity between recomputations. A configurable reserve leaves capacity available for future arrivals.
\end{itemize}

We evaluate the three schedulers on 180 matched workloads spanning three task-demand spreads and three capacity multipliers. The comparison measures both the service received by individual users and the system-level costs of providing it, including occupancy, scheduler time, and task stops.

The rest of this paper is organised as follows. Section 2 reviews related work. Section~\ref{sec:model} introduces the dynamic allocation model and evaluation criteria. Section~\ref{sec:iterative} presents Rollback and Catch-up DDRF. Sections~\ref{sec:plain} and~\ref{sec:extension} develop Precomputed DDRF and its reserve extension. Sections~\ref{sec:evaluation} and~\ref{sec:results} describe the experimental design and report the results. Section~\ref{sec:discussion} discusses the findings, and Section~\ref{sec:conclusion} concludes the paper.
\section{Related Work}
\label{sec:related-work}

Dominant Resource Fairness (DRF) uses each user's largest share across resource types to compare allocations for users with different resource demands \cite{ghodsi2011drf}. Parkes et al.\ extend DRF to more general settings and analyse the fairness properties attainable with indivisible allocations \cite{parkes2015beyond}. Wang et al.\ extend DRF to pools of heterogeneous servers, where the feasibility of placing a task depends on the capacities of individual servers \cite{wang2013drfh}. We study integer task allocations from a common resource pool. Precomputed Dominant Resource Fairness (PDRF) provides the immediate starting point for Precomputed DDRF \cite{metin2025precomputed}.

Kash et al.\ introduce a Dynamic DRF mechanism \cite{kash2014dynamic}. In their model, a known total of \(n\) users arrive sequentially, reveal their demands on arrival, and remain in the system. After the \(k\)th arrival, the mechanism can allocate up to \(k/n\) of each resource. Starting from the existing allocations, it raises the smallest dominant share, increasing the shares of all users tied at that level together until one resource reaches its limit. Each arrival makes another \(1/n\) of each resource available, so a newcomer can receive a dominant share of at least \(1/n\) while incumbents keep their existing allocations. The main difference of the present model is that there is no assumption on the number of prospective users. The system accommodates users on a rolling basis as they arrive.

Li et al.\ analyse the competitive ratio of this dynamic DRF mechanism and separately extend the model to users with bounded numbers of tasks \cite{li2015note,li2015bounded}. Psomas examines dynamic fair division in a broader treatment of mechanism design in dynamic environments \cite{psomas2017dynamic}.

Another line of work considers demands that vary over time. Fikioris et al.\ account for past allocations when applying DRF to such demands and analyse the incentives to misreport them \cite{fikioris2024dynamic}. Karma also addresses time-varying demands and uses credits earned by sharing unused resources to decide future allocations \cite{vuppalapati2023karma}. In our model, each user's per-task demands remain fixed throughout the session.

Vardi et al.\ study the fairness attainable when the number of users whose allocations can change at an arrival is limited, in a model with a single homogeneous resource \cite{vardi2022dynamic}. Im et al.\ likewise study dynamic allocation of a single resource. Their objective is to maintain an approximation to a target fair allocation while minimising how often jobs' allocations change \cite{im2020disruptions}. Friedman et al.\ formulate Dynamic Dominant Resource Fairness (DDRF) as a fairness optimisation problem with limits on the number of incumbents whose allocations can change at an arrival. Their multi-resource analysis considers binary demand vectors \cite{friedman2017controlled}. These models make disruption an explicit part of the fairness problem.

Kubernetes Kueue uses dominant resource shares to order admission and choose preemption targets across queues that borrow quota from a cohort. Its preemption strategies compare shares before and after admission and removal to avoid preemption loops \cite{kueuefairsharing}. The Hadoop YARN Fair Scheduler supports DRF and permits container preemption when a queue has stayed below its minimum or fair-share threshold for a configured interval \cite{hadoopfairscheduler}.

Zeidan et al.\ use DDRF for Dependency-Aware Dominant Resource Fairness, which accounts for inter-resource dependencies and compares active dominant shares on congested resources \cite{zeidan2026dependency}.
\section{System Model and Evaluation Criteria}
\label{sec:model}

\subsection{Resources and task demands}

We consider a shared pool of $m$ resource types with fixed
capacities $R_r>0$, where $r\in\{1,\ldots,m\}$.
Each user $i$ declares a fixed, nonzero demand vector
\[
d_i=(d_{i1},\ldots,d_{im}),
\qquad d_{ir}\in\mathbb{Z}_{\ge0},
\]
specifying the resources required by one task. An allocation
of $g_i$ tasks therefore assigns $g_i d_{ir}$ units of resource
$r$ to that user.

Users do not submit explicit maximum task counts. The number
of tasks they may be allocated is determined by the allocation
policy and the available capacities. Task counts are
nonnegative integers.

As introduced above, the per-task dominant share is
\[
ds_i=\max_{1\le r\le m}\frac{d_{ir}}{R_r}.
\]
If $g_i(t)$ tasks are allocated to user $i$ at time $t$, its
allocated dominant share is
\begin{equation}
	q_i(t)=g_i(t)ds_i.
	\label{eq:shares}
\end{equation}
Dominant shares are always calculated against the total fixed
capacities. Residual capacity and any capacity reserved for
future arrivals do not change this normalisation.

\subsection{Arrivals, departures, and sessions}

User $i$ arrives at time $a_i$ and departs at time $b_i>a_i$.
Its session is the interval $[a_i,b_i)$, with duration
\[
\ell_i=b_i-a_i.
\]
Let
\[
\mathcal{I}(t)=\{i:a_i\le t<b_i\}
\]
denote the set of active users at time $t$, and let
$n(t)=|\mathcal{I}(t)|$ be their number. An active user may
temporarily have zero allocated tasks while waiting for service.

A user's demand vector remains fixed throughout its session,
but its allocated task count may change. Each allocated task
holds its resources until the scheduler removes that allocation
or the user departs. At departure, all resources allocated to
the user are released. There are no separate task-completion
events within a session.

Session durations are determined externally to the allocation
policy. Allocating more tasks increases the service delivered
during a session but does not shorten that session. The
arrival and session-duration distributions are specified
in the experimental evaluation.

\subsection{Resource occupancy and residual capacity}

We assume that each allocated task continuously utilises
resources according to its user-declared Leontief demand vector.
Resource occupancy is the fraction of a resource's capacity
allocated to user tasks. Under this assumption, that fraction also
represents modelled task consumption.

The total allocated quantity of resource $r$ at time $t$ is
\[
C_r(t)=\sum_{i\in\mathcal{I}(t)}g_i(t)d_{ir}.
\]
An allocation is feasible if
\[
C_r(t)\le R_r
\qquad\text{for every resource }r.
\]
Define occupancy and residual capacity by
\begin{equation}
	u_r(t)=\frac{C_r(t)}{R_r},
	\qquad
	L_r(t)=R_r-C_r(t).
	\label{eq:util}
\end{equation}
Thus, $u_r(t)$ is a fraction of total capacity, whereas $L_r(t)$
is an absolute resource quantity. In Precomputed DDRF, residual capacity
serves as a buffer from which newcomers may be served.

For an observation interval $[t_0,t_1]$, average occupancy is
\begin{equation}
	U_r(t_0,t_1)
	=\frac{1}{t_1-t_0}\int_{t_0}^{t_1}u_r(t)\,dt.
	\label{eq:average-util}
\end{equation}
This weights each allocation by the time for which it remains
in effect. We examine occupancy both within individual
reallocation intervals and over the full observation period.

\subsection{Service received by users}

A user's final allocation does not describe all the service
it received. Two users departing with the same allocated
dominant share may have received that allocation at different
points in their sessions.

For a completed session, define accumulated service as
\begin{equation}
	J_i=\int_{a_i}^{b_i}q_i(t)\,dt,
	\label{eq:service}
\end{equation}
and session-average dominant share as
\begin{equation}
	\bar q_i=\frac{J_i}{\ell_i}.
	\label{eq:average-share}
\end{equation}
Waiting with no allocated tasks contributes zero to both
measurements.

Accumulated service $J_i$ records the total dominant-share
service received during the session. The average $\bar q_i$
records allocation intensity, allowing differences in service
to be distinguished from differences in session duration.
Users with equal $\bar q_i$ receive service at the same average
rate, while a longer session accumulates more total service.

Sessions still active at the observation endpoint are
identified separately from completed sessions.

\subsection{Response and operational costs}

First-service waiting time is the elapsed time between a user's
arrival and its first positive task allocation. A user that
departs without receiving an allocation is recorded as unserved;
its waiting time is not treated as an observed time to service.

Scheduling cost concerns the computation needed to determine
allocations. We measure this separately from the task starts
and stops required to apply allocation decisions. In particular,
a full recomputation need not imply that every existing task
is stopped: the scheduler may retain unchanged allocations
and apply only the differences.

The comparison therefore considers resource occupancy, admission response, scheduler
computation, and task allocation changes. These measurements
describe the operational trade-offs among the implementations.
Their relative importance depends on the requirements of
the application.
\section{Rollback and Catch-up DDRF}
\label{sec:iterative}

Let $q_i=g_i ds_i$ be the allocated dominant share of user $i$. Both schedulers maintain indexed heaps and update them after each task starts or stops. The forward heap selects the smallest $q_i$, breaking ties by larger $ds_i$ and then smaller user ID. Both variants use the reverse tie-breakers in the donor heap. Each scheduling step applies at most one change and allows the controller to process due events before the next step.

\subsection{Rollback DDRF}

Rollback DDRF makes room for a newcomer by undoing assignments one task at a time. It then assigns tasks in the forward DRF order, so the final allocation is the one static DRF would have produced had the newcomer been present from the start.

The rollback heap is a max-heap over users with at least one task. It ranks user $i$ by $(g_i-1)ds_i$, the allocated dominant share just before its last task in the forward DRF order.

First consider the order without ties. Forward DRF assigns each task to the user with the smallest allocated dominant share. The share of that user increases and the other shares stay fixed, so the minimum cannot decrease. The $k$th task of user $i$ is therefore placed in the forward order at its pre-assignment share $(k-1)ds_i$. Among user $i$'s running tasks, the last has the largest such share, $(g_i-1)ds_i$. It follows that the largest heap entry identifies the last task in forward order among all running tasks. After reclaiming it, the scheduler decreases $g_i$ by one and updates the heap. Repeating this step visits the running tasks in exactly the reverse of their forward order.

When pre-assignment shares tie, forward DRF assigns the task with larger $ds_i$ first. The rollback heap therefore reclaims the task with smaller $ds_i$ first. If the per-task shares also tie, forward DRF favours the smaller user ID, and rollback favours the larger one. These reverse tie-breakers maintain the inverse order at equal shares.

If the forward task fits, the scheduler starts it. Otherwise it stops the backward task if that task is later in static order, then reconsiders feasibility. If the forward task cannot fit and every running task precedes it, rebalancing ends.

For the proof, represent the forward DRF order as a sequence of user IDs, with one entry for each task assignment. A user's $k$th appearance represents its $k$th task. Consider the sequence generated by the assignment rule before imposing the capacity stopping condition. A \emph{prefix} consists of consecutive entries starting at the beginning of that sequence. For example, the first three entries of $(a,b,a,c,\ldots)$ assign two tasks to $a$ and one to $b$. Static DRF returns the longest prefix whose assignments fit within the resource capacities.

\begin{theorem}
With a fixed active set, demands, and capacities during rebalancing, Rollback DDRF reaches the allocation of fresh static DRF under the same deterministic assignment order. Its number of task stops is the minimum required to reach that allocation.
\end{theorem}
\begin{proof}
Let $x$ be the first entry in the sequence whose task is unassigned. Every task preceding $x$ is running. If $x$ fits, the entire prefix through $x$ is feasible, so fresh DRF assigns $x$. If $x$ does not fit and the latest running task $y$ follows $x$, the prefix through $y$ contains all running tasks and $x$. That prefix is infeasible, so fresh DRF never reaches $y$. Stopping $y$ removes a task absent from the reference. If $x$ does not fit and every running task precedes it, the current allocation is the feasible prefix ending just before $x$, which is exactly where fresh DRF stops. Each start or stop removes one difference from the reference allocation, so the process terminates and each stopped task is necessary.
\end{proof}

The proof applies to either direction of the per-task share tie-breaker when the backward heap reverses the same order. For a single arrival into a settled allocation, rollback peels back a suffix of the previous assignment sequence. For $n$ active users and $m$ resource types, a step takes $O(\log n+m)$ for the heap updates and resource check.

\subsection{Catch-up DDRF}

Catch-up DDRF is a heuristic approximation to static DRF. The heuristic is motivated by the static one-task gap bound $q_j-\min_i q_i\le ds_j$ for a completed static DRF fill \cite{metin2025precomputed}. In the static fill, the share just before a user's last assignment was a minimum, and the minimum could only increase afterwards. Catch-up uses the incumbent minimum as a local target and compares the donor's share after losing one task with the recipient's current share. A donor is eligible if her resulting share is higher, or if the shares are equal and the forward DRF tie-breaker would select the recipient first. At equality, the larger per-task dominant share takes precedence, followed by the lower user ID if the per-task shares also tie.

Catch-up DDRF sets the newcomer's reclamation target to the allocated dominant share of the user at the head of the forward heap when she arrives. The scheduler starts the selected task whenever it fits. If the task cannot fit, the scheduler considers reclamation while the recipient has an outstanding catch-up target. The scheduler ranks eligible donors by their current $q_j$ and searches the other candidates if the heap head fails the check. It clears the target once the recipient reaches or exceeds it. The evaluated implementation applies the same eligibility rule to a first task as to subsequent tasks.

This stopping condition can leave a later task running when rollback would reclaim it. A donor search takes up to $O(n)$ comparisons when the heap head is ineligible.

One specific problem arises when a second user arrives before the first newcomer has finished catching up. If the first newcomer is at the head of the forward heap, her current allocated dominant share may give the second newcomer a very low target, or even a target of zero. A low target can end reclamation after only one assignment, and a zero target prevents reclamation altogether. If more users arrive before a departure frees enough capacity, each can take its target from another newcomer who still holds few or no tasks. Reclamation can remain blocked across successive arrivals.

To prevent this, an arriving user inherits the outstanding target of the user at the head of the forward heap if that user is still catching up. Successive arrivals can then share a target, and the forward heap progressively fills them towards that level by selecting the least-served user at each assignment. Each user clears her own target once she reaches or exceeds it. When the last user still pursuing the shared target catches up, that target is no longer carried forward. Inheritance requires one check of the heap head per arrival.

\subsection{Dependence on capacity}

Both heap-based schedulers process assignments and reclamations one task at a time. The number of steps can grow with the numerical resource capacities, even when the numbers of users and resource types stay fixed. A fill with one user and unit demand on a single resource of integer capacity $R$ takes $R$ assignment steps, although the capacity needs only $O(\log R)$ bits to encode. This is the pseudo-polynomial dependence of the task-by-task heap implementations on capacity. The heap updates reduce the cost of choosing a user at each step, and Catch-up can additionally search for an eligible donor, but the schedulers still carry out one step per task assigned or reclaimed.

For a fixed active set, let $B=\sum_r R_r$ for integer capacities and nonzero integer task demands. At most $B$ tasks can run at once. Both variants reclaim only tasks that occur later than the next assignment in forward order. A reclamation therefore leaves that next position unchanged, while a successful assignment extends the feasible initial segment of the order. There can be at most $B$ successful assignments, and reclamations cannot outnumber the initially running tasks plus the successful assignments. Accordingly, the work between events is $O(B(\log n+m))$ for Rollback and $O(B(n+m))$ for Catch-up, excluding initial heap construction.

\section{Plain Precomputed DDRF: Residual Capacity as an Admission Buffer}
\label{sec:plain}

Precomputed DDRF uses full PDRF allocations to establish an allocation level
for the active user pool. Between full computations, it retains
this level and uses residual capacity to admit newcomers.
Departures replenish the residual capacity. A full recomputation
is triggered when a newcomer cannot be served at the retained
level or when departures cause a sufficiently large occupancy
drop.

We first describe plain Precomputed DDRF, which uses PDRF without the
heuristic extension. The extension and its reserve parameter
are introduced separately.

\subsection{Full PDRF allocation}

Consider a full computation at time $t$ and write
$I=\mathcal{I}(t)$ for the nonempty active user set.
Define the largest per-task dominant share as
\[
ds^{\ast}=\max_{i\in I}ds_i.
\]
A user attaining this value is called a \emph{pivot}.

Scaling user $i$'s demand vector by $ds^{\ast}/ds_i$ gives
a resource bundle whose dominant share is $ds^{\ast}$.
In the PDRF terminology, the collection of these scaled bundles, one for
each active user, is called a \emph{subcycle}. Its total requirement
for resource $r$ is
\begin{equation}
	S_r=\sum_{i\in I}\frac{ds^{\ast}}{ds_i}d_{ir}.
	\label{eq:subcycle}
\end{equation}
These subcycles may contain fractional task equivalents;
integer task counts are obtained after calculating how many
subcycles the capacities can accommodate.

Let
\begin{equation}
	k=\min_{r:S_r>0}\frac{R_r}{S_r}.
	\label{eq:pdrf}
\end{equation}
Thus, $k$ is the number of subcycles that fit within
the resource pool before task counts are rounded.
The corresponding dominant-share level is
\[
h=kds^{\ast}.
\]
PDRF assigns
\begin{equation}
	p_i=\left\lfloor
	k\frac{ds^{\ast}}{ds_i}
	\right\rfloor
	=\left\lfloor\frac{h}{ds_i}\right\rfloor
	\qquad (i\in I).
	\label{eq:base}
\end{equation}
Rounding is applied to each user's final task count;
$h$ itself is retained without rounding.

\begin{proposition}[Feasibility and minimum service]
	The PDRF allocation is feasible. It assigns at least one
	task to every active user if and only if $k\ge1$.
	\label{prop:service}
\end{proposition}

\begin{proof}
	For every resource $r$,
	\[
	\sum_{i\in I}p_i d_{ir}
	\le
	k\sum_{i\in I}\frac{ds^{\ast}}{ds_i}d_{ir}
	=kS_r
	\le R_r.
	\]
	If $k\ge1$, then $ds^{\ast}/ds_i\ge1$ gives $p_i\ge1$
	for every user. Conversely, a pivot receives
	$\lfloor k\rfloor$ tasks, which is zero when $k<1$.
\end{proof}

We use $k\ge1$ as the minimum-service condition for a full
PDRF allocation. In terms of scaled demands, it requires
enough capacity for at least one complete subcycle.
Failure of this condition means that PDRF cannot provide
the stated guarantee; it does not establish that every
possible allocation serving all users is infeasible.

\subsection{Retained allocation level and arrival handling}

Following a successful full allocation, Precomputed DDRF stores $h$
and the actual allocated resource totals
\[
C_r^{\mathrm{ref}}=\sum_{i\in I}p_i d_{ir}.
\]
The superscript $\mathrm{ref}$ identifies these totals as
the reference values established by the last full allocation.

Suppose a new user $i$ arrives. Using the retained level,
Precomputed DDRF calculates
\[
p_i=\left\lfloor\frac{h}{ds_i}\right\rfloor.
\]
The newcomer is admitted directly if
\begin{equation}
	p_i\ge1,
	\qquad
	p_i d_{ir}\le L_r
	\quad\text{for every resource }r,
	\label{eq:arrival-fit}
\end{equation}
where $L_r$ is the residual capacity immediately before
the assignment. Its allocation is then set to $g_i=p_i$,
and the residual capacities are updated accordingly.

A direct admission leaves incumbent allocations, the
retained level $h$, and the reference totals unchanged.
If the proposed allocation is zero or does not fit,
Precomputed DDRF recomputes PDRF over the current pool, including
the newcomer.

\subsection{Departures and the occupancy-drop trigger}

When a user departs, its entire allocation is released.
For each resource,
\[
L_r\gets L_r+g_i d_{ir}.
\]
The allocations of surviving users initially remain
unchanged.

Repeated departures can leave substantial residual
capacity while surviving users retain allocations
determined under greater competition. To readjust these
allocations, introduce a relative-drop parameter
$\varepsilon\in(0,1)$. After a departure, a full
recomputation is triggered if users remain and
\begin{equation}
	C_r<(1-\varepsilon)C_r^{\mathrm{ref}}
	\quad
	\text{for every }r\text{ with }C_r^{\mathrm{ref}}>0,
	\label{eq:departure-trigger}
\end{equation}
where $C_r=R_r-L_r$ is the current allocated quantity.

The experiments use $\varepsilon=0.10$. Thus, the trigger
requires a drop exceeding ten per cent of each positive
reference total. It is a relative decrease from the last
full allocation, rather than a ten-percentage-point
decrease in occupancy.

Every successful full recomputation replaces both $h$
and the reference totals. Direct admissions and ordinary
departures do not change these references. If the pool
becomes empty, no departure-triggered computation is
performed; the last level and references are retained.
A system that starts empty performs its first full
computation upon its first arrival.

\subsection{Service-guarantee failure}

Initialisation is required to satisfy $k\ge1$. If a later
triggered computation yields $k<1$, the system has reached
its first \emph{service-guarantee failure}. Observation
stops at this point without applying the candidate
allocation.

Until this stopping point, every active user has a
positive allocation under instantaneous event handling.
A newcomer either receives a positive allocation directly
or is included in a successful full recomputation.

\subsection{Applying a full reallocation}

A full computation determines new task counts $p_i$.
Let $g_i$ denote the existing counts, taking $g_i=0$
for a newly arriving user. The required change is
\[
\Delta g_i=p_i-g_i.
\]
Define $[x]_+=\max\{x,0\}$. The numbers of task-unit
starts and stops needed to apply the new allocation are
\begin{equation}
	N_{\mathrm{start}}
	=\sum_{i\in I}[\Delta g_i]_+,
	\qquad
	N_{\mathrm{stop}}
	=\sum_{i\in I}[-\Delta g_i]_+.
	\label{eq:net-changes}
\end{equation}
A departing user's ordinary resource release is
accounted for separately.

Allocation decreases are applied before increases.
After all decreases, each user's retained task count
is at most its new count. Subsequent increases therefore
keep resource use bounded by the feasible final
allocation. Tasks retained in both allocations need
not be interrupted.

Algorithm~\ref{alg:plain} summarises the event rules.
It treats event handling and allocation changes as
instantaneous; the numerical evaluation separately
accounts for scheduler computation time.

\begin{algorithm}[t]
	\caption{Plain Precomputed DDRF}
	\label{alg:plain}
	\begin{lstlisting}
Recompute($I$):
  Compute candidate $S,k,h,p$.
  If $k<1$: record service-guarantee failure and stop.
  Apply task-count decreases before increases.
  Set $g\gets p$.
  Store $h$, residual capacities, and $C^{\mathrm{ref}}$.

Arrival($i$):
  Add $i$ to $I$ with allocation zero.
  If no allocation level has been established:
    Recompute($I$).
  Otherwise:
    Set $p_i\gets\lfloor h/ds_i\rfloor$.
    If $p_i\ge1$ and $p_i d_{ir}\le L_r$ for every $r$:
      Assign $p_i$ tasks to $i$.
      Update residual capacities.
    Otherwise:
      Recompute($I$).

Departure($i$):
  Release user $i$'s allocation and remove $i$.
  If users remain and the departure trigger holds:
    Recompute($I$).
	\end{lstlisting}
\end{algorithm}

\subsection{Dominant-share bounds between reallocations}

For a fixed demand pool, let $g_i^{\mathrm{DRF}}$ denote
the task count assigned to user $i$ by DRF. The PDRF
allocation $p_i$ satisfies
\[
-1\le p_i-g_i^{\mathrm{DRF}}
<\frac{ds^{\ast}}{ds_i},
\]
as established in \cite{metin2025precomputed}.

The rounding formula also gives
\[
h-ds_i<p_i ds_i\le h.
\]
The following proposition shows that plain Precomputed DDRF preserves
this latter bound between full reallocations.

\begin{proposition}[Allocated dominant shares] 
	Under instantaneous event handling, every active user
	between successful full reallocations satisfies
	\begin{equation}
		g_i=\left\lfloor\frac{h}{ds_i}\right\rfloor,
		\qquad
		h-ds_i<q_i\le h.
		\label{eq:envelope}
	\end{equation}
	Consequently,
	\[
	\max_{j\in\mathcal{I}(t)}q_j-q_i<ds_i.
	\]
\end{proposition}

\begin{proof}
	A full allocation establishes the task-count formula.
	Direct admissions use the same retained level, and
	departures leave surviving task counts unchanged.
	The floor inequality gives
	\[
	\frac{h}{ds_i}-1<g_i\le\frac{h}{ds_i},
	\]
	and multiplication by $ds_i>0$ gives the stated bounds.
	Since every allocated dominant share is at most $h$,
	the final inequality follows.
\end{proof}

Thus, each user's allocated dominant share is less than
one of its own tasks' dominant share below the largest
current allocated dominant share. The level $h$ can
change at a full recomputation. The mechanism does not
store accumulated service as an offset against future
allocations.

\subsection{Computational cost}

For $n$ active users and $m$ resource types, a full
PDRF computation requires $\mathcal{O}(nm)$ arithmetic
operations. A direct admission requires
$\mathcal{O}(m)$ operations to calculate the newcomer's
dominant share, check feasibility, and update residual
capacities. A departure likewise requires
$\mathcal{O}(m)$ operations unless it triggers a full
recomputation.

For a fixed number of resource types, full computation
is linear in the user count, while direct admission
and ordinary departure handling take constant time.
The reserve extension sorts the active users before
its additional-task pass, which raises the cost of a
full computation to $\mathcal{O}(n\log n)$ for a fixed
number of resource types (Section~\ref{sec:extension}).
The residual buffer allows these inexpensive event
updates to replace full computations until one of the
reallocation conditions is met.

\subsection{Preliminary evaluation}

An initial pilot tested plain Precomputed DDRF over 32 independent
trajectories, each lasting 100 mean-session time units.
Direct admissions from the residual buffer served 638,928 of
638,961 arrivals (99.9948\%). The remaining 33 arrivals
triggered successful full recomputations. Time-weighted
occupancy was 75.95\% and 69.71\% on the two resources.
The pilot protocol and results are recorded in the
\href{https://github.com/serdarmetin/Dynamic-DRF-Family/blob/0ed3c5a8c9da88426a7b5581a19d2878234e601e/experiments/low-buffer-recomputation-pilot/README.md}{experiment archive}.

The pilot showed that residual capacity can absorb almost all
arrivals under the tested conditions. The unused capacity also
motivated the extension in Section~\ref{sec:extension}, which
uses part of the residual capacity to increase occupancy while
retaining a reserve for admissions. The subsequent experiments
therefore focus on extended Precomputed DDRF and examine how the reserve
affects occupancy and recomputation frequency.

\section{Controlling the Buffer with the PDRF Extension}
\label{sec:extension}

Plain Precomputed DDRF uses the residual capacity left by PDRF as
an admission buffer. Its size depends on the demand pool,
resource capacities, and rounding of task counts.
The plain mechanism does not independently control how
much of this residual capacity is allocated immediately
and how much remains available for subsequent arrivals.

We adapt the heuristic PDRF extension to provide this
control. Following a base PDRF calculation, the extension
attempts one additional task per user in ascending order
of allocated dominant shares. A reserve parameter limits
these additional assignments. Between full computations,
a retained share threshold determines which newcomers
are also eligible for an additional task.

\subsection{Full allocation with a reserve parameter}

Let $\beta\in[0,1)$ be the reserve parameter. First compute
the base PDRF task counts
\[
p_i=\left\lfloor\frac{h}{ds_i}\right\rfloor
\]
and their allocated resource totals
\[
C_r=\sum_{i\in I}p_i d_{ir}.
\]
The base allocation and its unrounded level $h$ are
calculated exactly as in Section~\ref{sec:plain}.

Sort users in ascending order of their base allocated
dominant shares $p_i ds_i$, breaking ties by user ID.
The ordering is fixed before additional assignments
begin. Visit each user once and grant one additional
task if
\begin{equation}
	C_r+d_{ir}\le(1-\beta)R_r
	\qquad\text{for every resource }r.
	\label{eq:reserve}
\end{equation}
After a successful assignment, update the resource
totals before considering the next user. If an
additional task does not fit within this budget,
skip that assignment and continue through the list.

Each user is considered only once and receives at most
one additional task. The procedure does not repeat
until the remaining capacity is exhausted.

The reserve parameter constrains the additional
assignments, rather than the base PDRF allocation.
If the base allocation already exceeds
$(1-\beta)R_r$ on some resource, its task counts are
retained. Consequently, $\beta$ is a control parameter
for the extension, not a guarantee that exactly a
fraction $\beta$ of every resource remains unused.

\subsection{Retaining the additional-task threshold}

To extend the admission rule to newcomers, retain the
base allocated dominant share of the last user granted
an additional task:
\begin{equation}
	c=p_j ds_j,
	\label{eq:cutoff}
\end{equation}
where $p_j$ is user $j$'s count \emph{before} that
additional assignment.

Because the list is ordered by base allocated dominant
share, $c$ is the largest such share among users granted
an extra task during the pass. It is used as an
eligibility threshold for subsequent arrivals.
It does not imply that every user below the threshold
received an extra task: some assignments may have
been skipped because their resource vectors did not fit.

If no additional task is assigned, the threshold is
left undefined and additional-task admission is
disabled until the next successful full computation.

After applying the extended allocation, store $h$,
$c$, and the actual post-extension resource totals
$C_r^{\mathrm{ref}}$. These totals become the references
for the departure-trigger rule. The retained $h$
remains the base PDRF level; it is not replaced by
a post-extension allocated share.

\subsection{Serving newcomers}

For a newcomer $i$, first calculate the base proposal
\[
p_i=\left\lfloor\frac{h}{ds_i}\right\rfloor.
\]
If $p_i<1$, or if this proposal exceeds the residual
capacity of any resource, trigger a full computation.
Otherwise, the base proposal can be served directly.

The newcomer is eligible for one additional task if
the retained threshold exists and
\begin{equation}
	p_i ds_i\le c.
	\label{eq:extra-eligible}
\end{equation}
The comparison uses the newcomer's allocated dominant
share \emph{before} receiving the additional task.

For an eligible newcomer, grant the additional task
only if
\begin{equation}
	(p_i+1)d_{ir}\le L_r
	\qquad\text{for every resource }r.
	\label{eq:extra-fit}
\end{equation}

If the additional task does not fit, the newcomer receives the feasible base allocation without triggering a full recomputation. This follows the same skipping rule as the extension pass. Had the newcomer been part of the original allocation set, the pass could likewise have skipped its additional task.

Departures and the relative occupancy-drop trigger
operate as in plain Precomputed DDRF. Every triggered full
computation now includes the extension and establishes
new reference totals and a new threshold.

\begin{algorithm}[t]
	\caption{PDRF extension with reserve and threshold admission}
	\label{alg:extension}
	\begin{lstlisting}
ExtendedFull($I,\beta$):
  Compute base $p,k,h$.
  If $k<1$: record service-guarantee failure and stop.
  Set $C_r\gets\sum_i p_i d_{ir}$.
  Set $c$ undefined.
  Fix order $O$ by ascending $(p_i ds_i,i)$.
  For each $i$ in $O$:
    If $C_r+d_{ir}\le(1-\beta)R_r$ for every $r$:
      Set $c\gets p_i ds_i$.
      Set $p_i\gets p_i+1$.
      Set $C\gets C+d_i$.
  Apply task-count decreases before increases.
  Set $g\gets p$.
  Store $h,c,C^{\mathrm{ref}}\gets C$, and residuals.

ExtendedArrival($i$):
  Add $i$ with allocation zero.
  If no allocation level has been established:
    ExtendedFull($I,\beta$).
  Otherwise:
    Set $p_i\gets\lfloor h/ds_i\rfloor$.
    If $p_i<1$ or $p_i d_{ir}>L_r$ for some $r$:
      ExtendedFull($I,\beta$).
    Otherwise:
      If $c$ exists and $p_i ds_i\le c$:
        If $(p_i+1)d_{ir}\le L_r$ for every $r$:
          Set $p_i\gets p_i+1$.
    Assign $p_i$ tasks and update residuals.
	\end{lstlisting}
\end{algorithm}

\subsection{Zero reserve and the buffering trade-off}

At $\beta=0$, the extension attempts additional tasks
against the full physical capacities. This is the
zero-reserve boundary of the same mechanism.
Residual capacity may nevertheless remain because
of task indivisibility, demand proportions, and
the single-pass limit.

A positive reserve limits additional assignments
after a full computation, leaving capacity available
for later arrivals. This can reduce reallocation
frequency at the cost of lower immediate and total occupancy.
The resulting buffer size and its operational effects
are measured in the evaluation.

Plain Precomputed DDRF resides at the opposite extreme from zero-reserve extended Precomputed DDRF, leaving all residual capacity available to admit arrivals. It performs no additional-task pass and retains no threshold \(c\). It remains an option for systems where the lower scheduling overhead achieved by omitting the extension’s sorting and additional assignments is preferable to higher resource occupancy.

The minimum-service check remains $k\ge1$, as defined
for the base PDRF allocation. The extension is applied
only after that check succeeds.

\subsection{Bounds on allocated dominant shares}

The extension changes the plain-policy share bounds
by allowing at most one task above each user's base
allocation.

\begin{proposition}[Extended allocated dominant shares]
	Under instantaneous event handling, every active user
	between successful full reallocations has either
	\[
	g_i=\left\lfloor\frac{h}{ds_i}\right\rfloor
	\quad\text{or}\quad
	g_i=\left\lfloor\frac{h}{ds_i}\right\rfloor+1.
	\]
	Consequently,
	\begin{equation}
		h-ds_i<q_i\le h+ds_i.
		\label{eq:extended-envelope}
	\end{equation}
\end{proposition}

\begin{proof}
	A full extended allocation adds at most one task to
	each base PDRF count. Direct admissions follow the
	same rule, while departures leave surviving counts
	unchanged. The lower bound follows from the base
	rounding inequality. Adding at most one task raises
	the allocated dominant share by at most $ds_i$,
	giving the upper bound.
\end{proof}

These bounds describe the extended allocation relative
to the retained level $h$.

\subsection{Computational cost}

For $n$ users and $m$ resource types, the base PDRF
calculation requires $\mathcal{O}(nm)$ arithmetic
operations. Sorting requires $\mathcal{O}(n\log n)$
comparisons, and the additional-task pass requires
$\mathcal{O}(nm)$ feasibility and update operations.
The full extended computation therefore costs
\[
\mathcal{O}(nm+n\log n).
\]
For a fixed number of resource types, this becomes
$\mathcal{O}(n\log n)$.

The retained threshold adds only a share comparison
and a possible extra feasibility check to direct
admission. Arrival handling therefore remains
$\mathcal{O}(m)$, or constant time for a fixed number
of resource types. Ordinary departure handling has
the same cost as in plain Precomputed DDRF.
\section{Experimental design}
\label{sec:evaluation}

\subsection{Workloads and capacity calibration}

We replay 180 matched workload cases per main configuration. Each replay spans 10 workload time units, with one workload time unit mapped to one second. The cases cross 20 fresh, independently seeded workload blocks, three demand spreads (0.05, 0.15, and 0.25), and three capacity multipliers (1, 2, and 4). Within a block, arrivals, departures, and user IDs are shared across spreads, and each spread's capacity vector is calibrated from the initial demands before scaling. Each workload starts with 200 users, with Poisson arrivals at rate 200 per workload unit and exponentially distributed session durations with mean one unit. The four main configurations account for 720 runs. An additional 120 runs cover the 4\% and 7.5\% reserves on the same 60 base-capacity cases.

The workload generator draws a fixed per-task CPU and memory demand vector for each user, both in the initial pool and at subsequent arrivals. It chooses one of the two resource coordinates uniformly to receive the larger raw demand. On a reference grid of size $G=10{,}000$, it draws that demand $\ell$ from the integers $1,\ldots,G$ with weights proportional to $\exp[-(\ell/G-0.5)^2/(2\sigma^2)]$, where $\sigma$ is the demand spread. Conditional on $\ell$, the other demand is drawn uniformly from the integers $0,\ldots,\ell$. Dominant shares are then computed using the calibrated resource capacities. Independent random streams generate demands, arrival intervals, and session durations. The same workload is replayed under all policies in a comparison.

The minimum-service condition in Proposition~\ref{prop:service} determines how we calibrate capacity. For each initial user pool, we first choose the resource-capacity ratio to balance the relative requirements of a PDRF subcycle across the two resources. We then set the scale so that exactly one subcycle fits before capacity rounding ($k=1$). This reference marks the threshold at which a full PDRF allocation gives every initial user at least one task. The tested capacity vectors are obtained by multiplying the reference by $1.5\alpha$ for $\alpha\in\{1,2,4\}$ and rounding each resource capacity to the nearest integer. Thus even the smallest setting begins above the minimum-service threshold, with $k\approx1.5$ for the initial pool. The capacity vector stays fixed during each replay. Later arrivals and departures change the active pool, so the initial calibration does not guarantee that $k\ge1$ at every later recomputation.

We compare Rollback DDRF, Catch-up DDRF, and Precomputed DDRF at 0\% and 2\% reserve at each capacity multiplier. At base capacity, the reserve sensitivity comparison adds 4\% and 7.5\% settings. The iterative variants share the forward tie-breaker favouring larger per-task dominant shares and reverse it in the donor heap. Precomputed DDRF uses the retained-level and relative departure-drop rules, with $\varepsilon=0.10$.

\subsection{Simulation and scheduler timing}

The controller combines a discrete-event workload simulation with execution of the C schedulers. Arrivals, departures, and task execution are simulated, while scheduler operations are executed and timed on one pinned logical CPU on an Intel Xeon Platinum 8370C host. Policy order was rotated across cases within the main batch and the reserve supplement. When the scheduler has no work to do, the simulation clock jumps to the next event.

The controller measures scheduler operations with \texttt{CLOCK\_MONOTONIC}. For each run, it estimates measurement overhead as the trimmed mean of 200,000 empty intervals after 1,000 warm-up measurements, discarding 1\% from each tail. It subtracts this overhead from each measured duration and floors the result at zero. The corrected duration advances the workload clock at one second per workload unit. Reported scheduler time is the sum of corrected operation durations, including initial allocation.

An operation is atomic in workload time. Its allocation changes take effect when it completes, provided it completes by the observation horizon. Events that become due during an operation are processed at the next operation boundary in trace order. For the heap-based schedulers, heap setup, event handling and individual assignment or reclamation steps are timed. For PDDRF, allocation decisions, full target calculations and application of net task-count changes are timed. A scheduler-induced removal contributes to task stops. Ordinary departures are counted separately. Actual task execution and the costs of checkpointing, migration and context switching are outside the timing model.

\subsection{Metrics and statistical comparisons}

At each capacity multiplier, we report arithmetic means across workloads for occupancy, scheduler time, task stops, and first-service wait. For the latter, we first compute the mean among served newcomers in each workload, giving each workload equal weight. The newcomer statistics cover sessions completed by the observation endpoint. First-service waits are measured among served newcomers, and users who depart unserved are counted separately.

The primary spread endpoint is the change in scheduler-induced task stops between spreads 0.05 and 0.25 at four times base capacity. We test the within-block difference for each main configuration and compare each other configuration's proportional change directly with that of CDDRF. The proportional change is represented by the ratio of the high-spread count plus one to the low-spread count plus one. We use exact two-sided paired sign tests, omit zero differences from the relevant test, and apply Holm's correction across the seven contrasts. The independent replication unit is the workload block.

\section{Results}
\label{sec:results}

\subsection{Per-user differences from RDDRF}

Of the schedulers compared with RDDRF, CDDRF gave completed newcomers the closest session-average allocations at all three capacities. Its mean absolute gaps were at most about 0.25 concurrent tasks and 0.020 percentage points of dominant share. PDDRF also gave newcomers similar session-average allocations at lower resource occupancy. With zero reserve, its mean resource occupancy was about 3--4 percentage points lower per resource, and the mean absolute per-user gaps across the tested capacities were no larger than about 0.55 concurrent tasks and 0.028 percentage points of dominant share. With a 2\% reserve, the occupancy gap widened to about 4--5.3 percentage points and the corresponding per-user gaps reached 0.68 tasks and 0.035 percentage points.

Table~\ref{tab:paired-service} compares each newcomer who completed a session in a separate replay of the same 180 workloads with that same user under RDDRF. We average task counts and allocated dominant shares over the full session, including the wait for first service, and subtract the RDDRF values. The signed and absolute differences give each of the 60 workloads at each capacity equal weight.

\begin{resulttable}[H]
\centering\small
\begin{resulttabular}{llrrrr}
\toprule
 & & \multicolumn{2}{c}{Tasks} & \multicolumn{2}{c}{Dominant share (pp)} \\
\cmidrule(lr){3-4}\cmidrule(lr){5-6}
$\alpha$ & Policy & Mean & MAE & Mean & MAE \\
\midrule
1 & CDDRF & -0.03 & 0.15 & -0.0084 & 0.0200 \\
 & PDDRF (0\%) & +0.11 & 0.26 & -0.0108 & 0.0277 \\
 & PDDRF (2\%) & +0.10 & 0.30 & -0.0135 & 0.0349 \\
\midrule
2 & CDDRF & +0.06 & 0.18 & -0.0027 & 0.0126 \\
 & PDDRF (0\%) & -0.05 & 0.30 & -0.0177 & 0.0232 \\
 & PDDRF (2\%) & -0.09 & 0.36 & -0.0226 & 0.0303 \\
\midrule
4 & CDDRF & +0.14 & 0.25 & -0.0009 & 0.0070 \\
 & PDDRF (0\%) & -0.40 & 0.55 & -0.0246 & 0.0258 \\
 & PDDRF (2\%) & -0.50 & 0.68 & -0.0301 & 0.0320 \\
\bottomrule
\end{resulttabular}
\caption{Paired differences from RDDRF in session-average tasks and dominant share. MAE denotes mean absolute error relative to RDDRF.}
\label{tab:paired-service}
\end{resulttable}

At four times base capacity, the mean absolute task difference was 0.25 for CDDRF and 0.55 and 0.68 for the two PDDRF settings. The corresponding dominant-share differences were 0.0070, 0.0258, and 0.0320 percentage points. At base capacity, both PDDRF settings gave the average newcomer about 0.10 more tasks while reducing mean dominant share. The two measures weight tasks differently because per-task dominant shares vary across users.

The signed mean task gaps were at most about half a task in magnitude, and the 95th percentiles of the absolute gaps ranged from 0.60 to 1.33 tasks. A small number of extreme task-count differences accounted for most of the variation, as shown in Section~\ref{sec:gap-variance}.

\subsection{Variation in per-user differences}
\label{sec:gap-variance}

Table~\ref{tab:gap-variance} reports the pooled within-workload standard deviation of the signed gaps. For each capacity, we centre the gaps in each of the 60 workloads on that workload's mean. If $\Delta_{wi}$ is the signed gap for user $i$ and $n_w$ is the number of matched users in workload $w$, the pooled variance is $\sum_w\sum_i(\Delta_{wi}-\bar{\Delta}_w)^2/\sum_w(n_w-1)$. The 95th percentile uses the absolute gaps pooled across the matched user observations.

\begin{resulttable}[H]
\centering\small
\begin{resulttabular}{llrrrrr}
\toprule
 & & \multicolumn{4}{c}{Tasks} & Dominant share \\
\cmidrule(lr){3-6}
$\alpha$ & Policy & SD & 95th pct. & $|\Delta|>10$ & SS share (\%) & SD (pp) \\
\midrule
1 & CDDRF & 3.10 & 0.65 & 79 & 98 & 0.0497 \\
 & PDDRF (0\%) & 10.80 & 0.75 & 159 & 99 & 0.0620 \\
 & PDDRF (2\%) & 11.24 & 0.87 & 168 & 99 & 0.0722 \\
\midrule
2 & CDDRF & 2.69 & 0.60 & 92 & 97 & 0.0242 \\
 & PDDRF (0\%) & 9.42 & 0.85 & 117 & 99 & 0.0374 \\
 & PDDRF (2\%) & 9.75 & 0.98 & 114 & 99 & 0.0444 \\
\midrule
4 & CDDRF & 6.89 & 0.61 & 163 & 99 & 0.0113 \\
 & PDDRF (0\%) & 9.46 & 1.23 & 135 & 99 & 0.0247 \\
 & PDDRF (2\%) & 12.08 & 1.33 & 169 & 99 & 0.0274 \\
\bottomrule
\end{resulttabular}
\caption{Dispersion of paired gaps from RDDRF. The count $|\Delta|>10$ identifies absolute task gaps above 10. SS share is a lower bound on the percentage of the within-workload task sum of squares contributed by those observations.}
\label{tab:gap-variance}
\end{resulttable}

The task-count SDs ranged from 2.69 to 12.08 tasks. In each comparison, fewer than 0.16\% of matched observations had absolute gaps above 10 tasks, and those observations contributed at least 97\% of the within-workload task sum of squares. We bounded their contribution using $|\Delta_{wi}-\bar{\Delta}_w|\geq\bigl||\Delta_{wi}|-|\bar{\Delta}_w|\bigr|$. In the most extreme case, 2\% PDDRF gave a user about 2,927 more concurrent tasks on average at four times base capacity, 6.4\% above RDDRF. The user's per-task dominant share was $1.23\times10^{-7}$, so the difference amounted to about 0.036 percentage points of dominant share.

Table~\ref{tab:gap-signs} pools matched observations across workloads and reports the mean gap separately for positive and negative differences. The two metrics have the same direction for a given user because each user's per-task dominant share is fixed. We omit ties from the conditional means. At base capacity most newcomers under PDDRF gained tasks, while the mean dominant-share loss among those who received less exceeded the mean gain among those who received more. At four times base capacity, about 83\% received fewer tasks under either PDDRF setting.

\begin{resulttable}[H]
\centering\small
\begin{resulttabular}{llrrrrr}
\toprule
 & & & \multicolumn{2}{c}{Tasks} & \multicolumn{2}{c}{Dominant share (pp)} \\
\cmidrule(lr){4-5}\cmidrule(lr){6-7}
$\alpha$ & Policy & More (\%) & Positive & Negative & Positive & Negative \\
\midrule
1 & CDDRF & 43.7 & +0.139 & -0.157 & +0.0133 & -0.0252 \\
 & PDDRF (0\%) & 63.4 & +0.293 & -0.214 & +0.0134 & -0.0527 \\
 & PDDRF (2\%) & 68.9 & +0.291 & -0.315 & +0.0155 & -0.0778 \\
\midrule
2 & CDDRF & 51.5 & +0.230 & -0.121 & +0.0095 & -0.0157 \\
 & PDDRF (0\%) & 42.8 & +0.295 & -0.305 & +0.0064 & -0.0357 \\
 & PDDRF (2\%) & 44.1 & +0.305 & -0.402 & +0.0087 & -0.0473 \\
\midrule
4 & CDDRF & 52.3 & +0.375 & -0.115 & +0.0058 & -0.0083 \\
 & PDDRF (0\%) & 17.1 & +0.435 & -0.574 & +0.0035 & -0.0304 \\
 & PDDRF (2\%) & 16.7 & +0.530 & -0.709 & +0.0056 & -0.0372 \\
\bottomrule
\end{resulttabular}
\caption{Mean signed gaps from RDDRF conditional on their direction. The percentage receiving more uses all matched observations as its denominator.}
\label{tab:gap-signs}
\end{resulttable}

The signed and mean absolute task-count differences were small. The 95th percentiles support their representativeness as a summary of the close agreement with RDDRF for most matched users. In every comparison, about 95\% of the absolute gaps were within 1.33 concurrent tasks. Rare, extreme gaps accounted for most of the within-workload task-count variance.

\subsection{Capacity comparison}

Table~\ref{tab:capacity-4} illustrates the comparison at four times base capacity, where the scheduler-time gap is largest. Each capacity comparison covers 60 matched workloads across three spreads and 20 blocks. The table reports arithmetic means. Occupancy is reported separately for each resource. Wait is the mean first-service wait among served completed newcomers. Stops exclude ordinary departures. The \href{https://github.com/serdarmetin/Dynamic-DRF-Family/blob/main/experiments/runs/spread-replication/complete-breakdown.md}{complete breakdown} includes the other capacities.

\begin{resulttable}[H]
\centering\small
\begin{resulttabular}{lrrrrr}
\toprule
Policy & R1 occ. (\%) & R2 occ. (\%) & Wait ($\mu$s) & Stops & Time (ms) \\
\midrule
RDDRF & 97.55 & 96.86 & 3.08 & 30,801.4 & 101.50 \\
CDDRF & 97.56 & 96.91 & 2.11 & 15,734.5 & 61.04 \\
PDDRF (0\%) & 93.41 & 92.77 & 11.70 & 2,851.5 & 23.60 \\
PDDRF (2\%) & 92.28 & 91.64 & 2.04 & 2,097.6 & 4.52 \\
\bottomrule
\end{resulttabular}
\caption{Results at capacity multiplier $\alpha=4$ across 60 matched workloads.}
\label{tab:capacity-4}
\end{resulttable}

Both heap-based variants achieved higher mean occupancy than the precomputed configurations at each capacity. PDDRF incurred fewer task stops than either heap-based variant at each capacity, and the 2\% setting had the lowest mean scheduler time at all three multipliers. Among completed newcomer sessions, the numbers ending without first service were 0 for RDDRF, 0 for CDDRF, 1 for zero-reserve PDDRF, and 0 for 2\% PDDRF.

As capacity quadrupled, mean scheduler time rose from 17.64 to 61.04 ms for CDDRF and from 27.42 to 101.50 ms for RDDRF. Zero-reserve PDDRF stayed comparatively stable at 25.18, 24.09, and 23.60 ms. CDDRF was faster than zero-reserve PDDRF at base capacity, and their ordering reversed at the larger capacities as CDDRF's scheduler time rose. RDDRF was slower than zero-reserve PDDRF at all three multipliers. The stable scheduler time of PDDRF is consistent with the capacity-scaling results for static PDRF \cite{metin2025precomputed}.

\subsection{Sensitivity to demand spread}

Table~\ref{tab:spread-4} shows the spread comparison at four times base capacity. Across all three capacities, raising spread from 0.05 to 0.25 increased mean scheduler time for both heap-based variants. The absolute increase was 3.91, 5.36, and 20.15 ms for CDDRF and 23.11, 45.17, and 94.94 ms for RDDRF at one, two, and four times base capacity, respectively. Higher capacity amplified the spread effect. At four times base capacity, mean PDDRF time ranged from 22.52 to 24.48 ms at zero reserve and from 4.46 to 4.63 ms at 2\% reserve.

\begin{resulttable}[H]
\centering\small
\begin{resulttabular}{lrrrrrr}
\toprule
 & \multicolumn{3}{c}{Scheduler time (ms)} & \multicolumn{3}{c}{Task stops} \\
\cmidrule(lr){2-4}\cmidrule(lr){5-7}
Policy & 0.05 & 0.15 & 0.25 & 0.05 & 0.15 & 0.25 \\
\midrule
RDDRF & 58.39 & 92.77 & 153.33 & 15,512.5 & 24,933.5 & 51,958.3 \\
CDDRF & 50.18 & 62.60 & 70.33 & 13,631.0 & 16,604.8 & 16,967.6 \\
PDDRF (0\%) & 22.52 & 23.80 & 24.48 & 1,521.2 & 2,310.2 & 4,723.0 \\
PDDRF (2\%) & 4.46 & 4.47 & 4.63 & 1,181.0 & 1,811.4 & 3,300.3 \\
\bottomrule
\end{resulttabular}
\caption{Mean scheduler time and task stops by demand spread at capacity multiplier $\alpha=4$. Each spread uses 20 matched workload blocks.}
\label{tab:spread-4}
\end{resulttable}

Moving from the lowest to the highest spread increased mean task stops for RDDRF and both PDDRF settings at every capacity. For CDDRF, stops fell by 355.2 at base capacity, then increased by 438.5 at twice and 3,336.6 at four times base capacity.

At four times base capacity, increasing spread from 0.05 to 0.25 increased task stops in all 20 blocks for each main configuration (largest Holm-adjusted p-value $1.34\times10^{-5}$). The median paired high-to-low stop ratios were 2.75 for RDDRF, 1.25 for CDDRF, 2.57 for zero-reserve PDDRF, and 2.60 for 2\% PDDRF. CDDRF had the smaller proportional increase in 20, 20, and 19 of the 20 blocks against RDDRF, zero-reserve PDDRF, and 2\% PDDRF, respectively (largest Holm-adjusted p-value $4.01\times10^{-5}$). The absolute median increase for CDDRF exceeded that of either PDDRF configuration, which started from lower stop counts.

\subsection{Reserve sensitivity}

Table~\ref{tab:reserve-sensitivity} compares the four reserves on the 60 base-capacity workloads. A 2\% reserve reduced mean scheduler time by 77\% relative to zero reserve, with mean occupancy about 1.05 percentage points lower on each resource. At base capacity, larger reserves further reduced mean scheduler time, task stops, and mean occupancy. Each positive reserve also had lower mean scheduler time and fewer stops than either heap-based variant at base capacity, and the 2\% setting retained both advantages at the larger multipliers.

\begin{resulttable}[H]
\centering\small
\begin{resulttabular}{lrrrr}
\toprule
Reserve & R1 occ. (\%) & R2 occ. (\%) & Time (ms) & Stops \\
\midrule
0\% & 94.44 & 93.78 & 25.18 & 1,319.5 \\
2\% & 93.37 & 92.72 & 5.68 & 915.1 \\
4\% & 92.32 & 91.69 & 3.46 & 807.6 \\
7.5\% & 90.67 & 90.02 & 1.98 & 739.3 \\
\bottomrule
\end{resulttabular}
\caption{Precomputed DDRF reserve sensitivity at base capacity ($\alpha=1$) across 60 matched workloads.}
\label{tab:reserve-sensitivity}
\end{resulttable}

\section{Discussion}
\label{sec:discussion}

Rollback DDRF gives an exact reference for the settled allocation. Its guarantee concerns a fixed active set during rebalancing. Catch-up DDRF replaces that requirement with an arrival-specific target. In the matched trace comparison this reduced scheduler time and interruptions at similar aggregate occupancy. Similar occupancy can coexist with different per-user task counts. The donor tie-breaker aligns the decision at equal shares with the forward assignment order. Catch-up can still differ from rollback because it uses a reclamation target and ranks donors by their current shares.

Precomputed DDRF had the lowest mean scheduler time with a 2\% reserve at every tested combination of spread and capacity. At four times base capacity, pooling the three spread settings gave mean scheduler times of 4.52 ms for 2\% PDDRF, 61.04 ms for CDDRF, and 101.50 ms for RDDRF. Zero-reserve PDDRF also had lower mean scheduler time than both heap-based variants at twice and four times base capacity. PDDRF incurred fewer task stops and achieved similar session-average service to RDDRF at lower resource occupancy. Residual capacity lets PDDRF admit newcomers between recomputations, which can reduce scheduling work.

The variance analysis (Section~\ref{sec:gap-variance}) supports the representativeness of the small signed and mean absolute task-count differences. In every comparison, about 95\% of matched observations were within 1.33 concurrent tasks of RDDRF, while rare, extreme gaps accounted for most of the within-workload variance. For users with very small per-task dominant shares, even a modest dominant-share gap can correspond to a large difference in task counts. Reporting both measures puts these rare cases in context and shows how closely the schedulers agreed for most users.

The runtime of a full PDDRF allocation depends on the number of active users and resource types. Its PDRF calculation uses $O(nm)$ arithmetic operations, and the reserve extension adds an $O(n\log n)$ sort and a per-user pass (Sections~\ref{sec:plain} and~\ref{sec:extension}). Increasing capacity can increase the task counts computed in that pass without increasing the number of users to process. This explains why measured scheduler time was comparatively stable at each fixed reserve as capacity increased. The total time still depends on how often full reallocations are triggered. The heap-based variants have a pseudo-polynomial dependence on capacity because they process individual task assignments and reclamations. Wider demand spread increased mean scheduler time for both heap-based variants at every capacity. The absolute spread penalty grew from 3.91 to 20.15 ms for CDDRF and from 23.11 to 94.94 ms for RDDRF between one and four times base capacity. Thus the capacity--spread interaction is a widening of the spread penalty, measured in milliseconds, as the pool grows.

Wider demand spread increased task interruptions under all four main configurations at four times base capacity. Catch-up had the smallest proportional increase, whereas PDDRF incurred fewer stops in absolute terms. The PDDRF results therefore distinguish a relatively stable computational cost from an interruption cost that remains sensitive to demand spread.

The trace results measure scheduling on one pinned logical CPU. They quantify task starts and stops separately from the costs of checkpointing, migration, and resumption. The operational comparison therefore depends on both the measured computation and the cost of interruptions in the deployment setting.
\section{Conclusion}
\label{sec:conclusion}

Rollback DDRF reproduces the static DRF allocation once rebalancing settles with a fixed active set. In the matched workloads, Catch-up DDRF came closest to Rollback DDRF in session-average task counts and dominant shares at all three capacities, while reducing scheduler time and task stops.

Precomputed DDRF also delivered similar session-average service. With zero reserve, its mean absolute per-user gap from Rollback DDRF was no larger than about 0.55 concurrent tasks and 0.028 percentage points of dominant share, with mean resource occupancy about 3--4 percentage points lower per resource. A 2\% reserve widened those gaps and further reduced scheduler time and task stops. At a fixed reserve, Precomputed DDRF's scheduler time remained comparatively stable as capacity increased.

\section*{Data and code availability}
The scheduler implementations, workload definitions, and replay instructions are available in the \href{https://github.com/serdarmetin/Dynamic-DRF-Family}{project repository}.

\section*{Declaration of generative AI use}
ChatGPT assisted with mathematical checks, implementation, data analysis and manuscript preparation. The manuscript and its claims remain subject to the author's verification and approval.

\bibliographystyle{elsarticle-num}
\bibliography{references}

@inproceedings{ghodsi2011drf,
 author={Ali Ghodsi and Matei Zaharia and Benjamin Hindman and Andy Konwinski and Scott Shenker and Ion Stoica},
 title={Dominant Resource Fairness: Fair Allocation of Multiple Resource Types},
 booktitle={8th USENIX Symposium on Networked Systems Design and Implementation},
 year={2011}, publisher={USENIX Association}}

@misc{metin2025precomputed,
 author={Serdar Metin}, title={Precomputed Dominant Resource Fairness},
 year={2025}, howpublished={arXiv:2507.08846v5},
 note={Revised 2 November 2026. \url{https://arxiv.org/abs/2507.08846v5}}}

@article{kash2014dynamic,
 author={Ian Kash and Ariel D. Procaccia and Nisarg Shah},
 title={No Agent Left Behind: Dynamic Fair Division of Multiple Resources},
 journal={Journal of Artificial Intelligence Research}, volume={51}, pages={579--603}, year={2014},
 note={\url{https://doi.org/10.1613/jair.4405}}}

@misc{wang2013drfh,
 author={Wei Wang and Baochun Li and Ben Liang},
 title={Dominant Resource Fairness in Cloud Computing Systems with Heterogeneous Servers},
 year={2013}, howpublished={arXiv:1308.0083},
 note={\url{https://arxiv.org/abs/1308.0083}}}

@misc{li2015note,
 author={Weidong Li and Xi Liu and Xiaolu Zhang and Xuejie Zhang},
 title={A Note on the Dynamic Dominant Resource Fairness Mechanism},
 year={2015}, howpublished={arXiv:1509.07935},
 note={\url{https://arxiv.org/abs/1509.07935}}}

@article{li2015bounded,
 author={Weidong Li and Xi Liu and Xiaolu Zhang and Xuejie Zhang},
 title={Dynamic Fair Allocation of Multiple Resources with Bounded Number of Tasks in Cloud Computing Systems},
 journal={Multiagent and Grid Systems}, volume={11}, number={4}, year={2015},
 doi={10.3233/MGS-150238}, note={\url{https://doi.org/10.3233/MGS-150238}}}

@phdthesis{psomas2017dynamic,
 author={Christos Alexandros Psomas},
 title={Algorithmic Mechanism Design in Dynamic Environments},
 school={University of California, Berkeley}, year={2017},
 note={\url{https://www2.eecs.berkeley.edu/Pubs/TechRpts/2017/EECS-2017-89.html}}}

@inproceedings{fikioris2024dynamic,
 author={Giannis Fikioris and Rachit Agarwal and {\'E}va Tardos},
 title={Incentives in Dominant Resource Fair Allocation Under Dynamic Demands},
 booktitle={Algorithmic Game Theory}, pages={108--125},
 publisher={Springer}, year={2024}, doi={10.1007/978-3-031-71033-9_7},
 note={\url{https://doi.org/10.1007/978-3-031-71033-9_7}}}

@article{vardi2022dynamic,
 author={Shai Vardi and Alexandros Psomas and Eric Friedman},
 title={Dynamic Fair Resource Division},
 journal={Mathematics of Operations Research}, volume={47}, number={2},
 pages={945--968}, year={2022}, doi={10.1287/moor.2021.1155},
 note={\url{https://doi.org/10.1287/moor.2021.1155}}}

@misc{im2020disruptions,
 author={Sungjin Im and Benjamin Moseley and Kamesh Munagala and Kirk Pruhs},
 title={Dynamic Weighted Fairness with Minimal Disruptions},
 year={2020}, howpublished={arXiv:2001.06841},
 note={\url{https://arxiv.org/abs/2001.06841}}}

@article{parkes2015beyond,
 author={David C. Parkes and Ariel D. Procaccia and Nisarg Shah},
 title={Beyond Dominant Resource Fairness: Extensions, Limitations, and Indivisibilities},
 journal={ACM Transactions on Economics and Computation},
 volume={3}, number={1}, pages={1--22}, year={2015},
 doi={10.1145/2739040}, note={\url{https://doi.org/10.1145/2739040}}}

@inproceedings{friedman2017controlled,
 author={Eric J. Friedman and Christos-Alexandros Psomas and Shai Vardi},
 title={Controlled Dynamic Fair Division},
 booktitle={Proceedings of the 2017 ACM Conference on Economics and Computation},
 year={2017}, note={\url{https://www.cs.cmu.edu/~cpsomas/EC17_CDFD.pdf}}}

@inproceedings{vuppalapati2023karma,
 author={Midhul Vuppalapati and Giannis Fikioris and Rachit Agarwal and Asaf Cidon and Anurag Khandelwal and {\'E}va Tardos},
 title={Karma: Resource Allocation for Dynamic Demands},
 booktitle={17th USENIX Symposium on Operating Systems Design and Implementation},
 year={2023}, note={\url{https://www.usenix.org/conference/osdi23/presentation/vuppalapati}}}

@misc{kueuefairsharing,
 author={{Kubernetes SIG Scheduling}},
 title={Kueue Fair Sharing},
 howpublished={Kueue documentation, version 0.21},
 note={\url{https://kueue.sigs.k8s.io/v0.21/docs/concepts/fair_sharing/}}
}

@misc{hadoopfairscheduler,
 author={{Apache Software Foundation}},
 title={Apache Hadoop Fair Scheduler},
 howpublished={Apache Hadoop documentation, version 3.5.0},
 note={\url{https://hadoop.apache.org/docs/current/hadoop-yarn/hadoop-yarn-site/FairScheduler}}
}

@misc{zeidan2026dependency,
 author={Braik Zeidan and Francesca Fossati and Sahar Hoteit and Stefano Secci},
 title={Dependency-Aware Dominant Resource Fairness for Multi-Tenant Multi-Resource Systems},
 year={2026},
 howpublished={arXiv:2606.25540},
 note={\url{https://arxiv.org/abs/2606.25540}}
}

\end{document}